\documentclass[10pt]{article}

\usepackage[margin=2cm]{geometry}
\usepackage{amsfonts}
\usepackage{graphicx} 
\usepackage{subfig}
\usepackage{cite}
\usepackage{caption}
\usepackage{amsmath}
\usepackage{amssymb}
\usepackage{color}
\usepackage[dvipsnames]{xcolor}
\usepackage{soul}
\usepackage[normalem]{ulem}
\usepackage{overpic}
\usepackage[hidelinks]{hyperref}
\usepackage{afterpage}
\usepackage{float}
\usepackage{mathtools}
\usepackage{xcolor}
\usepackage{authblk}  
\usepackage[T1]{fontenc}
\usepackage[utf8]{inputenc}
\usepackage{epsfig}
\usepackage{float} 
\usepackage[toc,page]{appendix}
\usepackage{tikz}
\hypersetup{
    colorlinks,
    linkcolor={red!50!black},
    citecolor={blue!50!black},
    urlcolor={blue!80!black}
}

\title{\textbf{Log--Boson Stars}}
\title{\textbf{Logarithmic Boson Stars}}

\author[1]{Juan Carlos Degollado\footnote{jcdegollado@icf.unam.mx}}

\affil[1]{\normalsize Instituto de Ciencias Físicas, Universidad Nacional Autónoma de México,
Apartado Postal 48-3, 62251, Cuernavaca, Morelos, México}

\author[2]{Elías Castellanos\footnote{elias.castellanos@tec.mx}}
\affil[2]{\normalsize Escuela de Ingeniería y Ciencias
Tecnológico de Monterrey 
Carr. Lago de Guadalupe Km. 3.5,
Estado de México 52926, México.}

\author[3]{Guillermo Chac\'on-Acosta\footnote{gchacon@cua.uam.mx}}
\affil[3]{\normalsize Departmento de Matem\'aticas Aplicadas y Sistemas  
Universidad Aut\'onoma Metropolitana-Cuajimalpa  
Av. Vasco de Quiroga 4871,
Ciudad de Mexico, 05348, México}

\author[4,5]{Jorge Mastache\footnote{jh.mastache@mctp.mx}}

\affil[4]{ Secretaría de Ciencia, Humanidades, Tecnología e Innovación,
Av. Insurgentes Sur 1582, Col. Crédito Constructor,
Alc. Benito Juárez, 03940 Ciudad de México, México}

\affil[5]{ Mesoamerican Centre for Theoretical Physics,
Universidad Autónoma de Chiapas,
Ciudad Universitaria, Carretera Zapata Km.~4,
Real del Bosque (Terán),
29040 Tuxtla Gutiérrez, Chiapas, México}

\date{}

\begin{document}

\maketitle

\begin{abstract}
We investigate spherically symmetric equilibrium configurations of self gravitating complex scalar fields with a logarithmic self interaction in general relativity.
We find that localized, nodeless configurations exist for negative values of the coupling parameter, while the corresponding asymptotic behavior does not support bound-state solutions for positive coupling. The resulting family of solutions exhibits a maximum mass and the characteristic spiral structure in the mass frequency diagram. In the weak coupling limit, the solutions smoothly recover the properties of mini BS, with deviations that scale linearly with the magnitude of the logarithmic coupling. In the strong coupling regime, an appropriate rescaling of the radial coordinate and frequency reveals a universal family of solutions independent of the coupling strength. In particular, the maximum mass decreases as the inverse square root of the coupling, while the rescaled maximum mass approaches the universal value $M_{\mathrm{max}}\sqrt{|\beta|}\simeq 0.19968$. We also find that, at their respective maximum mass configurations, exhibit a higher maximum compactness than mini BS. 
\end{abstract}


\newpage

\section{Introduction}
\label{sec:introduction}

Boson stars (BSs) have attracted interest as theoretical laboratories for strong field gravity and as potential astrophysical compact objects~\cite{Jetzer:1991jr,Yoshida:1994xi,Schunck:2003kk,Guzman:2005bs,Balakrishna:2006ru,Liebling:2012fv,Cardoso:2021ehg,Macedo:2013jja,Choi:2019mva}. Unlike fermionic stars, whose stability is supported by degeneracy pressure, BSs rely on a balance between gravitational attraction and effects of self interactions \cite{Ruffini1767, Seidel:1990jh,Zeng:2025fjg}. 
This makes them particularly sensitive to the form of the scalar potential \cite{Macedo:2016wgh,VasquezFlores:2019eht,Siemonsen:2020hcg,Pitz:2023ejc}.
Early studies of BSs focused on massive scalar fields without self interactions, giving rise to the configurations known as mini BSs, as well as on models incorporating polynomial self interactions \cite{Kaup:1968zz,Colpi:1986ye,Balakrishna:1997ej, Chavanis:2022fvh}. 
%
These studies have established that self interactions can increase the maximum mass of the configurations beyond that of mini BSs and significantly modify their stability properties \cite{Sanchis-Gual:2021phr,Brito:2024biy}. Subsequent works extended that framework to include non polynomial potentials, opening new avenues for exploring the structure and stability of self-gravitating scalar field configurations. A particularly interesting example is provided by axion BSs, whose periodic self-interaction potentials are inspired by that of the QCD axion, establishing a connection between these configurations and particle physics\cite{Peccei:1996ax,Svrcek:2006yi}. Furthermore, the nonlinear effects associated with these potentials can give rise to new branches of solutions, including highly compact configurations with extended regions of radial stability compared with mini BSs \cite{Guerra:2019srj,Boskovic:2021nfs,Delgado:2020udb,Bautista:2024mnk}.

These developments motivate further investigations into alternative forms of scalar field self interactions and their influence on the properties of self gravitating configurations. 
Logarithmic nonlinearities have been used in the context of nonlinear Schrödinger equations and Bose Einstein Condensates (BECs). In the latter, they been explored as an effective framework for describing physical effects beyond the standard Gross--Pitaevskii approximation, including long range correlations and many-body effects \cite{Avdeenkov:2011mj,Zloshchastiev:2025}.
Moreover, logarithmic nonlinearities give rise to distinctive localization properties and admit Gaussian-type solutions, highlighting their potential to support self localized configurations \cite{PhysRev.183.1186}.
Indeed, it has been shown that logarithmic condensates can sustain self localized configurations even in the absence of an external trapping potential, a feature not exhibited by conventional Gross--Pitaevskii systems \cite{Bialynicki-Birula:1979toe,Bialynicki-Birula:1976tja,Zloshchastiev:2017}. Further evidence of the distinctive role of logarithmic nonlinearities comes from studies of the stability of BECs, which reveal qualitatively different behavior in the weak  and strong coupling regimes. For instance, Bouharia \cite{bouharia2015stability} has shown that the condensate remains stable for both signs of the logarithmic coupling at weak coupling, whereas strong coupling leads to markedly different dynamics, collapse for positive coupling and oscillations at a fixed frequency for negative coupling. Furthermore, logarithmic interactions also lead  to the formation of quantum droplet-like configurations, i.e., self-sustainability or self-confinement emerges  \cite{Castellanosdroplets1:2021omh,Castellanosdroplets2:2025omh}. This self-confinement behavior also appears in the relativistic regime, within a flat spacetime geometry \cite{Castellanosdroplets3:2026omh}.
These findings motivate exploring how logarithmic nonlinearities shape self gravitating scalar field configurations, where the interplay between scalar field self interactions and gravity may lead to distinctive equilibrium properties.
In the non-relativistic regime, self-gravitating configurations are described as Bose-Einstein condensates of non-relativistic bosons confined by their own gravity. This approach provides a connection between the equilibrium properties of the configuration and the collective behavior of their constituent particles \cite{Castellanos:2020omh,Mastache:2024pfn}. Numerical studies of the Gross-Pitaevskii-Poisson system have also characterized how particle number and repulsive self-interactions determine equilibrium branches and halo-size scaling~\cite{Guzman:2026slq}. For condensates with contact and logarithmic interactions, a Gaussian variational treatment relates equilibrium structure to radial dynamics and the pressure associated with changes in the configuration size~\cite{Mastache:2024pfn}.

These observations have motivated the investigation of logarithmic self interactions in a general relativistic setting. 
In general relativity, scalar fields with logarithmic self interactions have been considered in some specific contexts. Chavanis introduced a relativistic logotropic model based on a complex scalar field with a logarithmic potential, providing a unified description of dark matter and dark energy within a single framework \cite{PhysRevD.106.063525}. Another application was presented by da Rocha, who studied compact superfluid stars in the context of covariant logarithmic scalar gravity on a brane, solving the coupled Einstein--Klein--Gordon (EKG) system with logarithmic self interaction \cite{PhysRevD.83.124028}. 
In addition, Koutvitsky and Maslov considered the EKG equations with a real scalar field with a logarithmic potential in spherical symmetry.
They obtained approximate solutions using an asymptotic expansion in the gravitational coupling and showed numerically that suitable initial data lead to long lived, nearly periodic configurations
they called \textit{pulsons}~\cite{PhysRevD.83.124028}.

In this work, we construct and systematically investigate spherically symmetric equilibrium configurations of a self gravitating \textit{complex} scalar field with a logarithmic self interaction in general relativity. We refer to these configurations as Logarithmic Boson Stars (LogBSs). We characterize their equilibrium properties by examining the maximum mass, the scaling behavior, and the limiting behavior of the solutions, with particular emphasis on how these properties depend on the strength of the self interaction.
We found the emergence of a universal behavior in the limit of strong interaction that resembles the solutions in logarithmic BECs.

The paper is organized as follows:
In Section \ref{sec:framework} we introduce the general framework of a scalar field minimally coupled to Einstein gravity. In Section \ref{sec:log-bs} we specialize in spherical symmetry and present the elements used to solve the EKG equations numerically and present some useful  quantities that are used to describe the models. In Section \ref{sec:results} a characterization of the solutions along the results is given. Finally, in Section \ref{sec:conclusions} we present some concluding remarks.
Throughout this work, we use natural units $G=c=\hbar=1$. 

\section{Framework and Formalism}
\label{sec:framework}
We consider the EKG model with the action given by 
\begin{eqnarray}
\label{eq:action}
 \mathcal{S}=\int d^4 x
\sqrt{-g}
\left[
\frac{R}{16\pi}
-\frac{1}{2}\left(\nabla_\alpha \Psi^*\nabla^\alpha \Psi+U(\left|\Psi\right|^2)
\right)\right]~,
\end{eqnarray}
where $R$ is the Ricci scalar associated with the spacetime metric $g_{\alpha\beta}$, which has determinant $g$, $\Psi$ is a complex scalar field, * denotes complex conjugate
and $ U(|\Psi|)$ denotes the scalar potential, 
$\mu$ is the scalar field mass parameter and $\beta$ controls the strength of the logarithmic self interaction. 
We have included a mass term in the potential to recover the mini BS limit in the absence of self interactions.
However, as we shall see, $\mu$ sets a reference scale for the scalar field in the week gravity regime.
%
The Einstein--SF equations, 
obtained by varying \eqref{eq:action} with respect to the metric and the scalar field are
\begin{eqnarray}
\label{eq:Einstein}
&&
R_{\alpha\beta}-\frac{1}{2}g_{\alpha\beta}R=8 \pi  T_{\alpha\beta}, 
\end{eqnarray}
and 
\begin{eqnarray}
\label{eq:kg} 
&&
\nabla_{\alpha}\nabla^{\alpha}\Psi=\frac{d U}{d\left|\Psi\right|^2} \Psi,
\end{eqnarray}  
where the energy-momentum tensor is given by
\begin{eqnarray}
\label{eq:tmunu} 
T_{\alpha\beta}
&=& \frac{1}{2}\left[
 \nabla_\alpha\Psi^* \nabla_\beta\Psi 
+\nabla_\beta\Psi^* \nabla_\alpha\Psi  
-g_{\alpha\beta}  \left( 
  \nabla^\gamma \Psi^* \nabla_\gamma\Psi +U(\left|\Psi\right|^2) \right) \right]
 \ .
\end{eqnarray} 
The action given in~\eqref{eq:action} is invariant under the global $U(1)$ transformation $\Psi\rightarrow e^{i\alpha}\Psi$, which gives rise to a conserved Noether current. We define this current as
\begin{eqnarray}
j^\mu=-\frac{i}{2}\left(
\Psi^*\nabla^\mu\Psi
-\Psi\nabla^\mu\Psi^*
\right),
\label{eq:current}   
\end{eqnarray}
which satisfies the conservation law
\begin{eqnarray}
\nabla_\mu j^\mu=0.
\label{eq:cons-current}
\end{eqnarray}
The associated normalized conserved charge is
\begin{eqnarray}
N=\int_\Sigma j^\mu n_\mu\,d\Sigma,
\label{eq:numberdef}
\end{eqnarray}
where $\Sigma$ is a spacelike hypersurface and $n^\mu$ is its future directed unit normal vector. This quantity is commonly interpreted as the particle number of the bosonic configuration. 

\section{Logarithmic Boson stars}
\label{sec:log-bs}
%
In this section, we establish a spherically symmetric framework for the description of a BS. By imposing spherical symmetry on both the spacetime geometry and the scalar field, the EKG system simplifies to a set of coupled ordinary differential equations, allowing for a systematic analysis of stationary solutions.

\subsection{Spherically symmetric configurations}

We shall consider static and spherically symmetric solutions of the field equations \eqref{eq:Einstein} and \eqref{eq:kg}. The spacetime geometry under these assumptions is described by the line element
\begin{equation}
ds^2=-\alpha^2(r)\,dt^2+a^2(r)\,dr^2
+r^2\left(d\theta^2+\sin^2\theta\,d\varphi^2\right).
\label{eq:metric}    
\end{equation}
Furthermore, we assume the complex SF has an harmonic time dependence,
\begin{eqnarray}
\Psi(t,r)=\frac{\phi(r)}{\sqrt{4\pi}}\,e^{-i\omega t},
\label{eq:ansatz_phi}
\end{eqnarray}
where $\phi(r)$ is a real radial profile and $\omega$ is the field frequency. 
The extra factor $\sqrt{4\pi}$ is introduced for comparisson with the literature \cite{Colpi:1986ye}.
As mentioned above, we will focus on a logaritmic self interaction with a potential defined in terms of the radial profile as
\begin{eqnarray}
U(\phi^2)=\mu^2\phi^2+
\beta\phi^2\left[\ln(\phi^2)-1\right].
\label{eq:potential_phi}  
\end{eqnarray}
%
With the metric \eqref{eq:metric} and the ansatz \eqref{eq:ansatz_phi}
the independent Einstein equations become
\begin{equation}
\frac{a'}{a}
=\frac{a^2-1}{2r}
+\frac{r a^2}{2}\left(
\frac{\omega^2\phi^2}{\alpha^2}
+\frac{(\phi')^2}{a^2}
+U(\phi^2)\right),
\label{eq:ee-a}
\end{equation}
and
\begin{equation}    
\frac{\alpha'}{\alpha}
=\frac{1-a^2}{2r}
+\frac{r a^2}{2}\left(
\frac{\omega^2\phi^2}{\alpha^2}
+\frac{(\phi')^2}{a^2}
-U(\phi^2)\right).
\label{eq:ee-alpha}
\end{equation}
where a prime denotes differentiation with respect to $r$.
The corresponding radial Klein Gordon (KG) equation reads
\begin{eqnarray}
\phi''
+\left(
\frac{2}{r}
+\frac{\alpha'}{\alpha}
-\frac{a'}{a}
\right)\phi'
+a^2\left[
\frac{\omega^2}{\alpha^2}
-U_{\phi}
\right]\phi=0.
\label{eq:kg-phi}
\end{eqnarray}
where $U_{\phi}$ denotes the derivative
    \begin{equation}
U_{\phi}=\left.\frac{dU}{d\phi^2}\right.
=\mu^2+\beta\ln(\phi^2).
\end{equation}
Equations~(\ref{eq:ee-a}) to (\ref{eq:kg-phi}) form the system of ordinary differential equations governing the equilibrium configurations.
The implementation of the boundary conditions necessary to solve the system is described below.
Throughout the numerical analysis, we set $\mu=1$.

\subsection{Boundary conditions and numerical integration}
\label{se:boundaryc}

Regularity at the center requires
\begin{equation}
a(0)=1,\qquad
\alpha(0)=1,\qquad
\phi(0)=\phi_0,\qquad
\phi'(0)=0.
\end{equation}
Here, $\phi_0$ serves as a parameter labeling the family of equilibrium solutions. The initial condition $\alpha(0)=1$ is adopted for numerical convenience and the physical normalization of the time coordinate is imposed after integration by requiring $\alpha(\infty)=1$.
In practice, for numerical purposes it is more accurate to assume regular expansions near the origin of the form,
\begin{equation}
a(r)=1+a_2r^2+O(r^4),\qquad
\phi(r)=\phi_0+\phi_2r^2+O(r^4).
\end{equation}
Then, the equations of motion can be used to determine the coefficients $a_2$ and $\phi_2$ yielding
\begin{equation}
a(r)=1+\frac{r^2}{6}
\left[\omega^2\phi_0^2+U(\phi_0^2)\right]
+O(r^4),
\label{eq:a0}
\end{equation}
and
\begin{equation}
\phi(r)=\phi_0+\frac{\phi_0r^2}{6}
\left(U_{\phi_0}-\omega^2\right)+O(r^4),
\label{eq:phi0}
\end{equation}
where  
$U_{\phi_0} = U_{\phi}(\phi_0)
=\mu^2+\beta\ln(\phi_0^2).$
These expansions provide regular initial data at a small radius $r=\varepsilon>0$, avoiding the apparent singular terms proportional to $1/r$ in the field equations at the origin. \\
In the asymptotic region,
for a given value of $\phi_0$, the frequency $\omega$ is determined by imposing the condition
\begin{equation}
\phi(r)\rightarrow0
\qquad \text{as}\qquad r\rightarrow\infty.
\end{equation}
%
whereas for the metric coefficients it is requiered that
\begin{equation}
\alpha(r)\rightarrow1,
\qquad
a(r)\rightarrow
\left(1-\frac{2M}{r}\right)^{-1/2},
\end{equation}
where $M$ is the total gravitational mass. Since the lapse  function $\alpha$,  is rescaled after integration to enforce the asymptotic condition, the frequency of the scalar field must be transformed consistently under the same scaling.

We solve the system ~(\ref{eq:ee-a}--\ref{eq:kg-phi}) numerically using a fourth-order Runge–Kutta method on a finite radial grid, from a small radius 
$r_{\rm min}$  to a sufficiently large radius.
For a given central amplitude $\phi_0$, the corresponding frequency $\omega$ is determined through a shooting method, imposing regularity at the origin and requiring the scalar field to decay to zero at the outer boundary. 

\subsection{Quantities for Analysis}
\label{sec:global}

The equilibrium configurations are characterized by their gravitational mass and frequency. Other quantities such as the number of particles and pressure both radial and tangential, provide complementary information about the structure of the stars.\\
The gravitational mass is obtained from the asymptotic behavior of the radial metric function. In the areal coordinates in the line element in Eq.~\eqref{eq:metric}, the mass enclosed within a sphere of radius $r$ is defined as
\begin{equation}
m(r)=\frac{r}{2}\left[1-\frac{1}{a^2(r)}\right].
\label{eq:mass_function}    
\end{equation}
The total mass is computed as
\begin{equation}
M=\lim_{r\rightarrow\infty}m(r).
\label{eq:total_mass}
\end{equation}
The conserved number of particles Eq.~\eqref{eq:numberdef} can be expressed as
\begin{equation}
N= \int_0^\infty
r^2a(r)\phi^2(r)\frac{\omega}{\alpha(r)}\,dr.
\label{eq:particle_number}    
\end{equation}
%
The energy density $\rho$, radial pressure $p_r$ and tangential pressure $p_t$ provide a local characterization of the matter distribution and its coupling to the spacetime geometry.
In particular, the difference between $p_r$ and $p_t$ quantifies the anisotropy that affects the equilibrium structure and compactness of the configurations.
For the static metric~\eqref{eq:metric} 
the energy density is 
\begin{eqnarray}
\rho= \frac{1}{2}\left(
\frac{\omega^2\phi^2}{\alpha^2}
+\frac{(\phi')^2}{a^2}
+U(\phi^2)\right),
\label{eq:rho-def}
\end{eqnarray}
and the radial and tangential pressure are
\begin{eqnarray}
p_r= \frac{1}{2}\left(
\frac{\omega^2\phi^2}{\alpha^2}
+\frac{(\phi')^2}{a^2}
-U(\phi^2)\right), \qquad
p_t= \frac{1}{2}\left(
\frac{\omega^2\phi^2}{\alpha^2}
-\frac{(\phi')^2}{a^2}
-U(\phi^2)\right).
\label{eq:press-def}
\end{eqnarray}
These quantities will be used to analyze the equilibrium branches, identify the maximum mass configuration, and investigate the dependence of the stellar properties on the parameter $\beta$.

\section{Results}
\label{sec:results}

\begin{figure}[H]
\centering
\includegraphics[scale=0.5]
{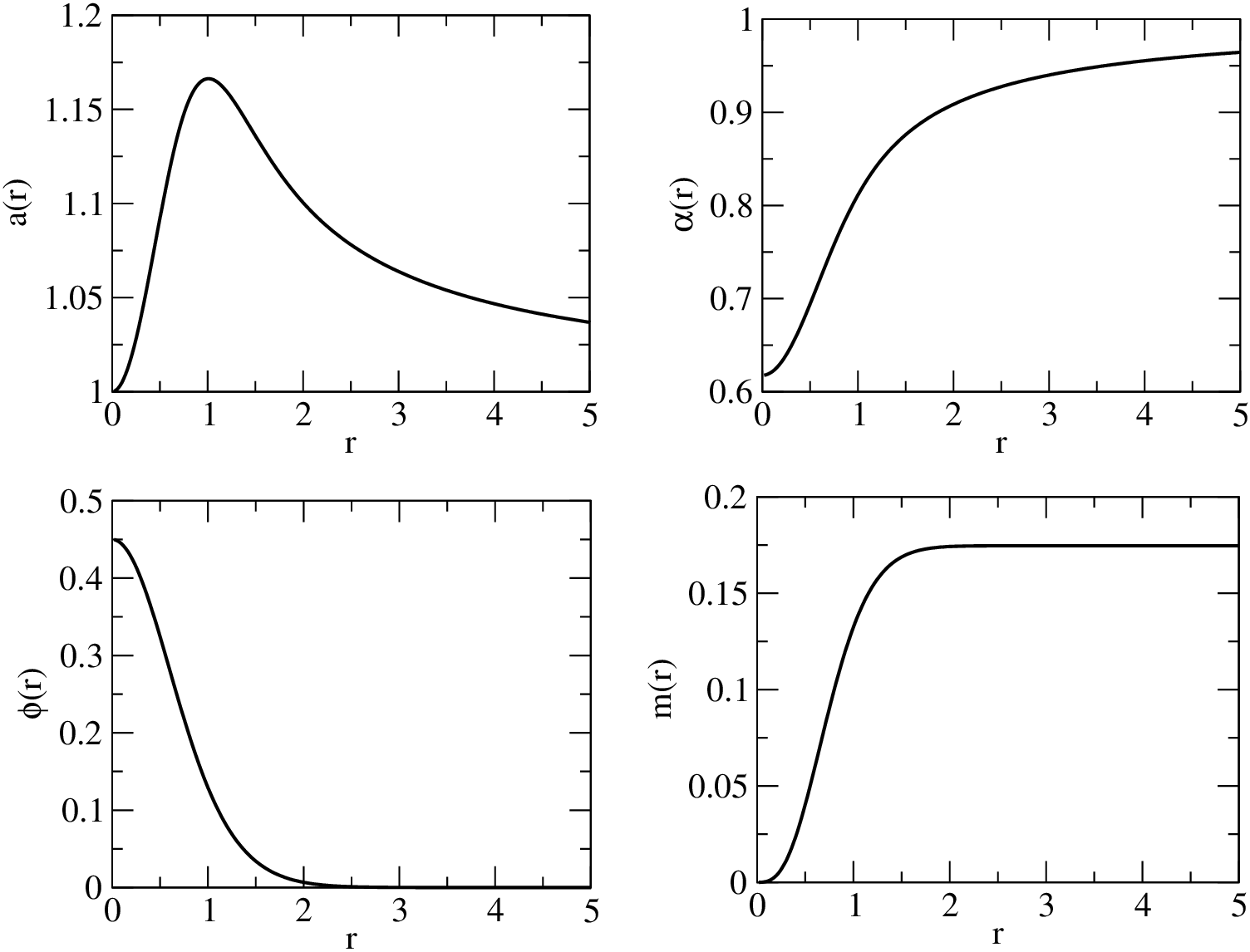}
	\caption{Radial metric coefficient $a$, lapse function $\alpha$, scalar field amplitude $\phi$, and mas $m(r)$ as a function of $r$ for typical solution with $\beta = -1$ and $\phi_0 = 0.45$, $\omega = 2.00623$.}
	\label{fig:plot_mcb-1phi0.45}
\end{figure}

\begin{figure}[H]
\centering
\includegraphics[scale=0.5]
{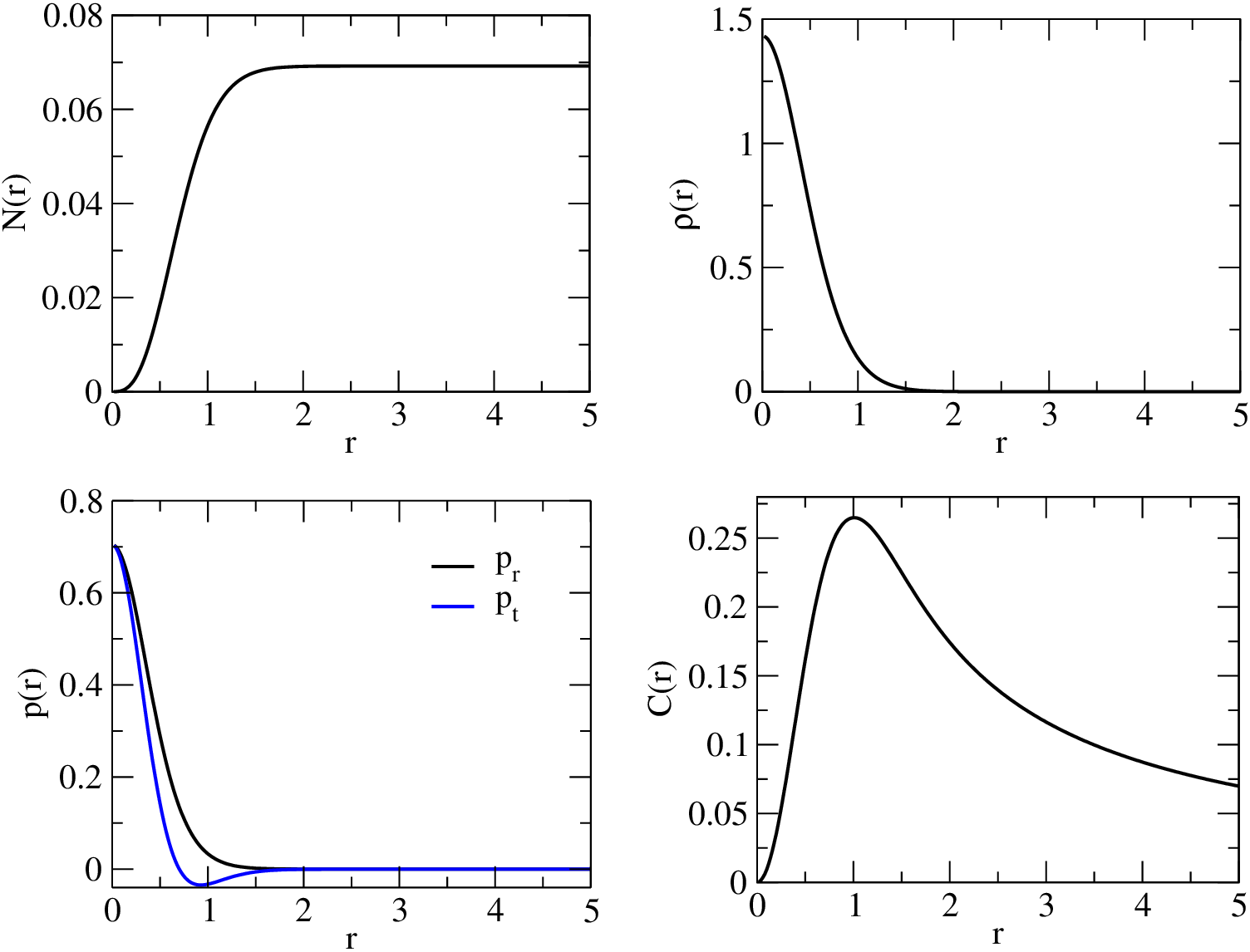}
	\caption{Number of particles $N(r)$, energy density $\rho(r)$ tangential $p_r(r)$ and radial $p_t(r)$ pressures and the local compactness for the same configuration as Fig.~\ref{fig:plot_mcb-1phi0.45}.}
	\label{fig:plot_propb-1phi0.45}
\end{figure}

\begin{figure}[H]
\centering
\includegraphics[scale=0.46]{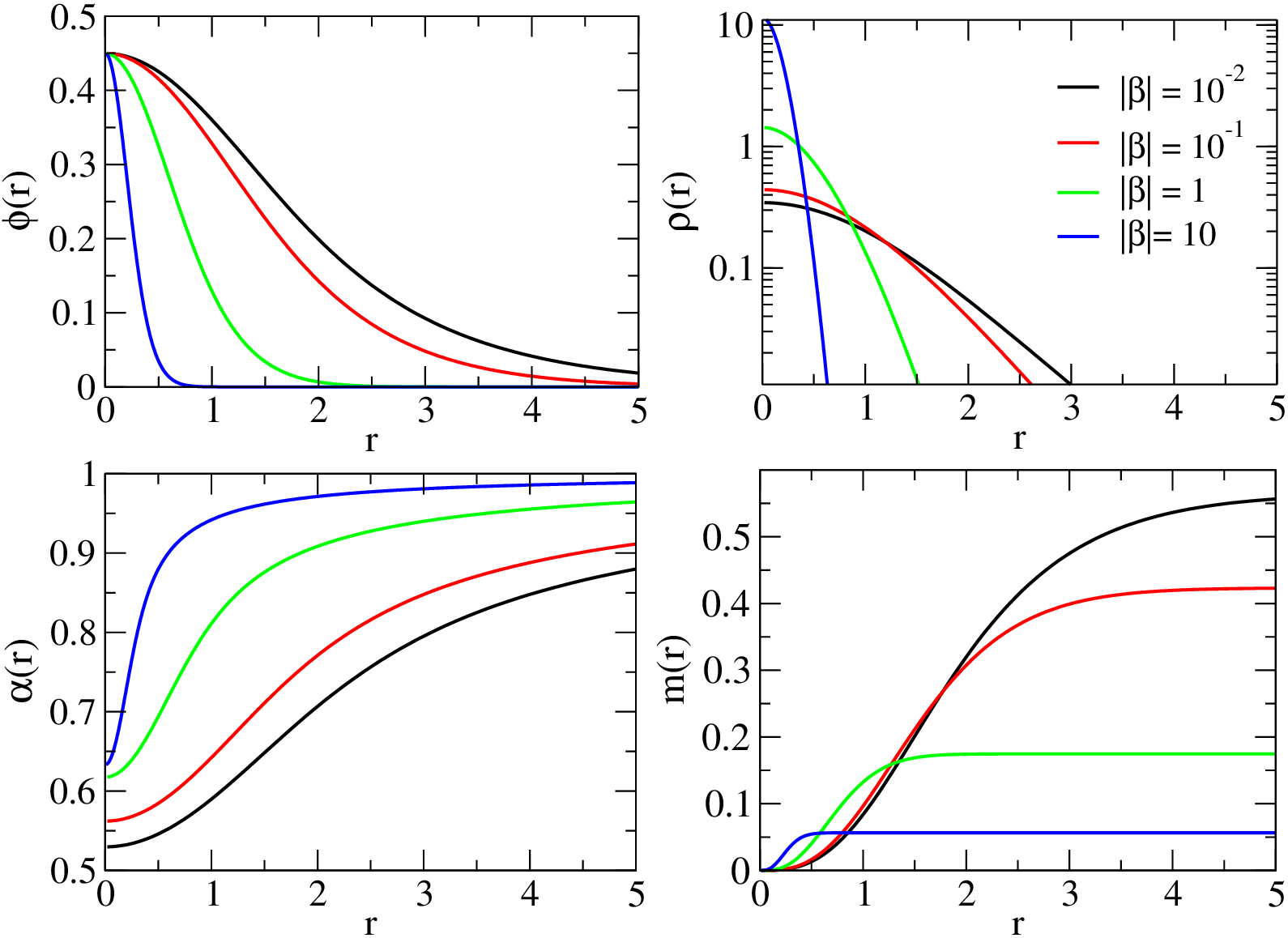}
	\caption{Radial profiles of the scalar field, energy density (logarithmic scale), lapse function, and enclosed mass for configurations with different values of $\beta$ and fixed central amplitude $\phi_0=0.45$.}
	\label{fig:plot_properties-bs-phi0.45}
\end{figure}

To explore the space of solutions for LogBSs, we focus on nodeless configurations corresponding to the fundamental states. We construct families of solutions by varying the central scalar field amplitude $\phi_0$ and adjusting the field frequency $\omega$ to satisfy the required boundary conditions. We restrict the coupling parameter to $\beta<0$, as motivated by the existence of localized solutions in the flat space limit (a further discussion is included in Appendix \ref{sec:appendix}). 
We first analyze the radial profiles of representative solutions and then investigate the global properties of the equilibrium sequences, with particular emphasis on the maximum mass and the limiting regimes of weak and strong coupling.
In the weak coupling limit, $\beta\to0^{-}$, the logarithmic contribution vanishes and the model approaches that of a massive complex scalar field, recovering the standard mini BS solutions. In the opposite regime, $|\beta|\to\infty$, the rescaled field equations approach a limiting system in which the mass parameter $\mu$ becomes subdominant. This limit 
will be discussed in subsection \ref{sec:universal}.\\
The radial profiles of the metric functions $\alpha(r)$ and $a(r)$, the scalar field amplitude $\phi(r)$, and the mass function $m(r)$ for a representative solution with $\beta=-1$ and $\phi_0 = 0.45$ are shown in Fig.~\ref{fig:plot_mcb-1phi0.45}. Figure~\ref{fig:plot_propb-1phi0.45} displays the corresponding particle number density, energy density $\rho$, radial and tangential pressures, $p_r$ and $p_t$, together with the local compactness $C(r) := 2m(r)/r$. 
%
Both the radial scalar field profile and the energy density attain their maximum values at the center and decrease monotonically towards zero at large distances, describing a localized matter distribution. Accordingly, the enclosed gravitational mass and the particle number increase with radius and asymptotically approach constant values, corresponding to the total mass and particle number of the configuration. The metric functions exhibit the typical behavior of a regular, asymptotically flat BS solution. Regarding the matter distribution, the radial and tangential pressures are generally unequal, indicating that these configurations exhibit pressure anisotropy. Interestingly, the tangential pressure can become negative in some regions of the star, reflecting the nontrivial contribution of the logarithmic interaction to the effective stress energy tensor.
Figure~\ref{fig:plot_properties-bs-phi0.45} shows the radial profiles of the scalar field, energy density, lapse function, and enclosed mass for configurations with the same central amplitude, $\phi_0$, but different values of $\beta$. As $\beta$ increases, the scalar field distribution becomes increasingly concentrated, leading to more compact configurations. This behavior is accompanied by a decrease in the enclosed mass, which approaches a smaller asymptotic value corresponding to the total mass of the configuration.

\begin{figure}[H]
\centering
\includegraphics[scale=0.48]{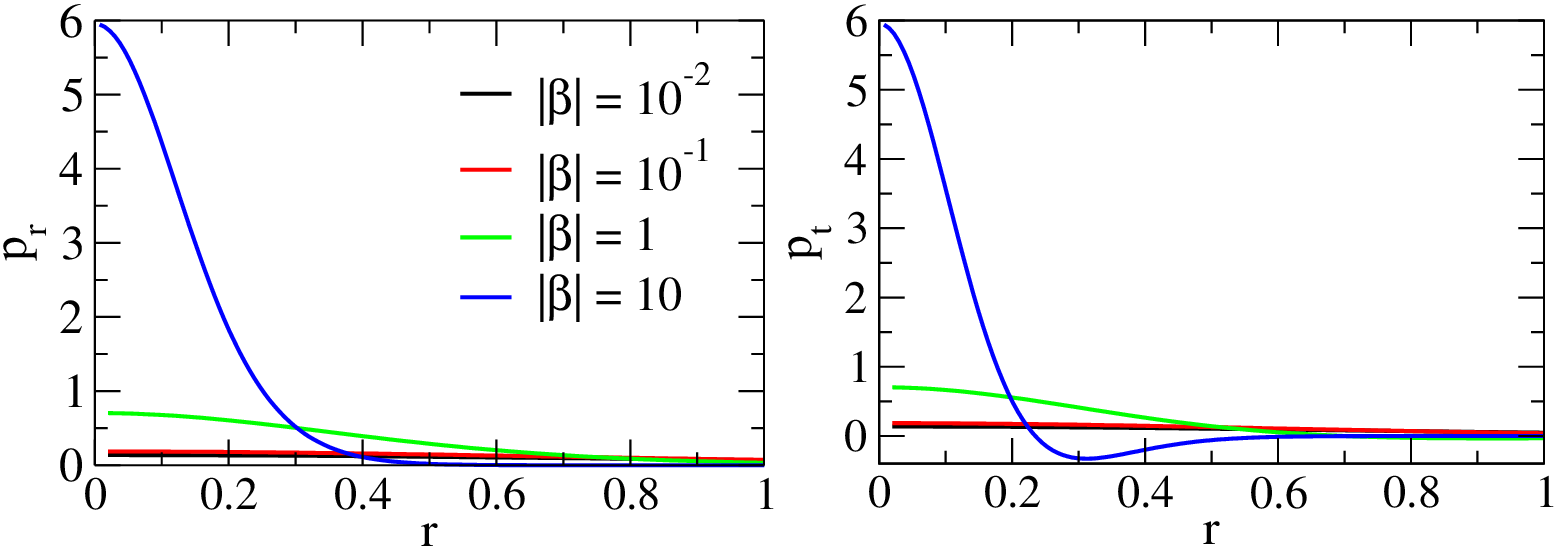}
	\caption{Radial profiles of the pressures for configurations with different values of $\beta$ and fixed central amplitude $\phi_0=0.45$. The plot shows a zoomed-in view of the region near the stellar center.}
	\label{fig:plot_pr_phi0.45}
\end{figure}

\begin{figure}[H]
\centering
\includegraphics[scale=0.45]{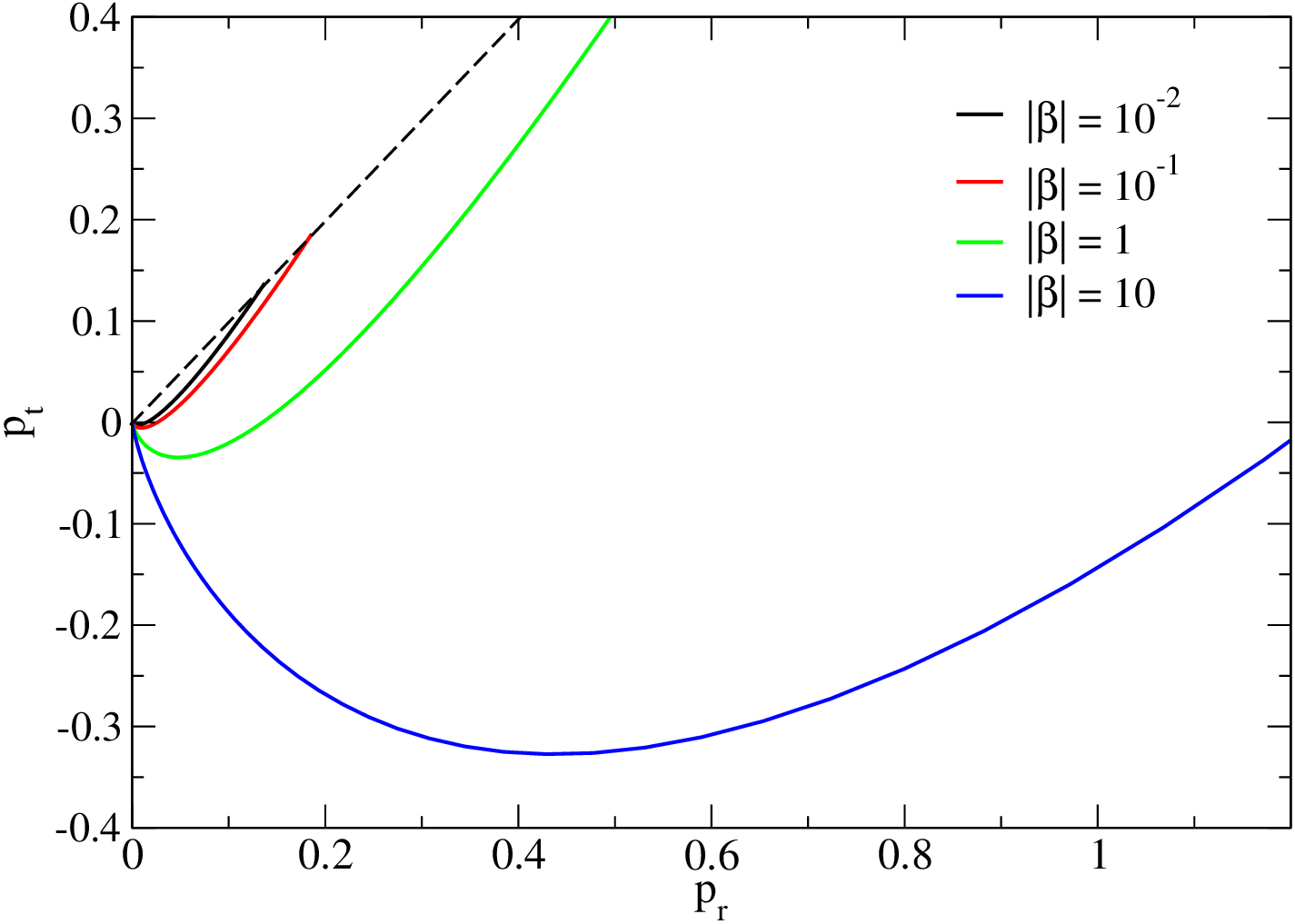}
	\caption{Parametric curves of the tangential pressure versus the radial pressure for different values of $\beta$ for configurations with $\phi_0=0.45$. The dashed line represents the identity $p_t=p_r$, while deviations from it indicate pressure anisotropy within the configurations.}	\label{fig:plot_anisotropy_phi0.45}
\end{figure}

Figure~\ref{fig:plot_pr_phi0.45} shows the radial and tangential pressure profiles for configurations with different values of $\beta$. As the magnitude of $|\beta|$ increases, both pressure components become larger near the center. Furthermore, the tangential pressure develops a pronounced negative region close to the center, well within the stellar interior. 
Figure~\ref{fig:plot_anisotropy_phi0.45} shows the parametric curves $(p_r(r),p_t(r))$.
The departure from the identity line, $p_t=p_r$ (dashed black line) illustrates the pressure anisotropy within the configurations.
This feature becomes more prominent in the strong coupling regime, highlighting the significant anisotropy induced by the logarithmic self interaction.
%

The exact Gaussian solution of the logarithmic Klein-Gordon equation in Minkowski spacetime provides an analytical reference for the pressure anisotropy. As shown in Appendix~\ref{sec:appendix}, its tangential pressure changes sign while the radial pressure remains positive. This reference helps identify how self-gravity modifies the stress distribution.

\begin{figure}[H]
\centering
\includegraphics[width=0.6\linewidth]{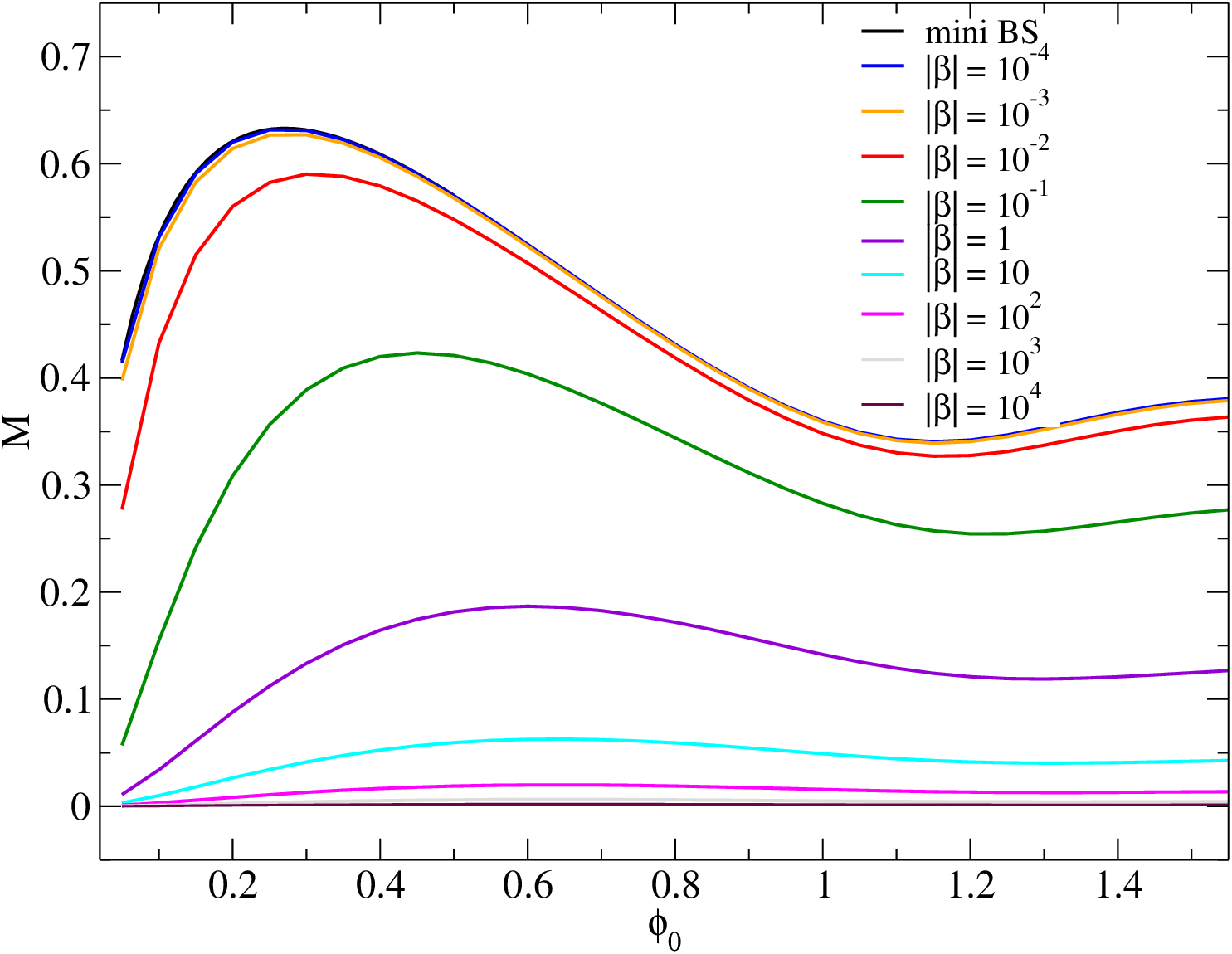}
	\caption{Mass $M$, as a function of the central scalar field amplitude $\phi_0$ for some values of the coupling parameter $\beta$, together with the mini BS configuration. As $\beta\to0^{-}$, the curves converge toward the mini BS
    while preserving their overall shape, characterized by a maximum-mass configuration followed by a decrease in mass as $\phi_0$ increases.}
	\label{fig:massvsphi0}
\end{figure}

\begin{figure}[H]
\centering
\includegraphics[width=0.6\linewidth]{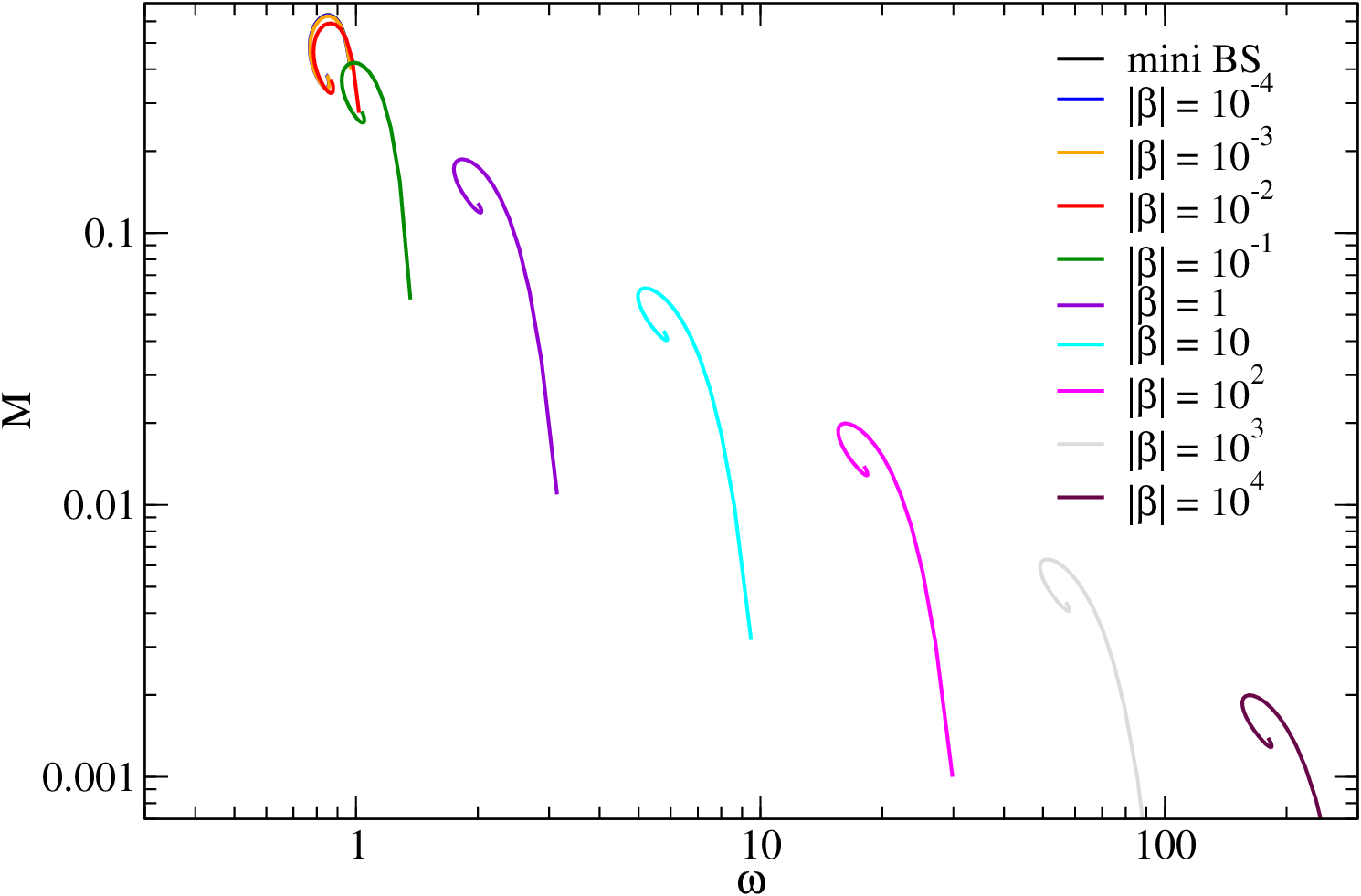}
	\caption{Mass of the configurations $M$, as a function of the frequency $\omega$ for some values of $\beta$, with the mini BS curve included for reference. The axes are displayed on a logarithmic scale. As $\beta\to0^{-}$, the curves converge toward the mini BS curve and become virtually indistinguishable for sufficiently small $|\beta|$.}
	\label{fig:massvsw}
\end{figure}

\begin{figure}[H]
\centering
\includegraphics[width=0.6\linewidth]{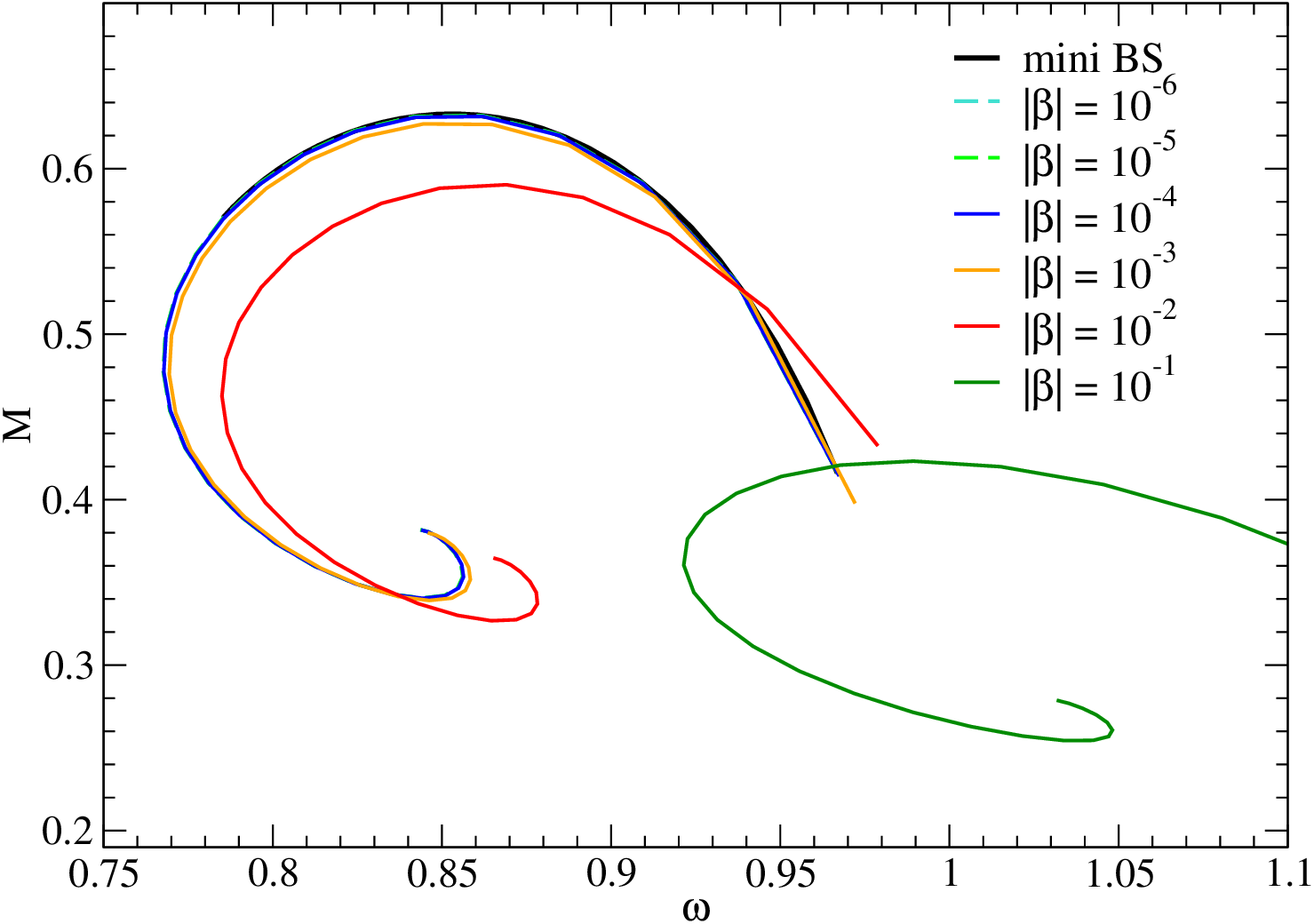}
	\caption{Mass $M$, as a function of $\omega$ for small values of $|\beta|$. The figure focuses on the low $|\beta|$ regime to better resolve the convergence of the LogBS sequences toward the mini BS curve.}
	\label{fig:massvswzoom}
\end{figure}

In the following discussion, we describe some global properties of families of solutions.
Figure~\ref{fig:massvsphi0} shows the mass as a function of the central amplitude $\phi_0$ for selected values of the coupling parameter $\beta$. 
The mini BS case is included for comparison.
The mass initially increases with $\phi_0$, reaches a maximum, and then decreases as the central amplitude grows further. This behavior is qualitatively similar to that found in sequences of neutron stars. In this system, the maximum mass configuration is commonly associated with the onset of a change in stability along the equilibrium sequence~\cite{Shapiro:1983du}. However, a definitive assessment of stability requires a dedicated analysis~\cite{Seidel:1990jh}.
Figure~\ref{fig:massvsw} displays the mass as a function of the angular frequency $\omega$. Larger values of $|\beta|$ lead to increasingly deviations from the mini BS case. Nevertheless, the overall behavior remains qualitatively similar, the mass reaches a maximum along the sequence, and the curves exhibit the characteristic spiral like structure of BS models~\cite{Liebling:2012fv}. As in the mass amplitude relation, the turning points may provide indications of possible changes in stability of the configurations.
Figure~\ref{fig:massvswzoom} shows the mass as a function of the angular frequency $\omega$ for some values of $\beta$. As $|\beta|$ decreases, the corresponding mass frequency curves approach the mini BS curve and become practically indistinguishable for $|\beta|\lesssim10^{-4}$. This convergence is also reflected in Table~\ref{tab:mini_boson_limit}, which lists the central scalar field amplitude $\phi_0^{*}$, the maximum mass $M_{\rm max}$, and the angular frequency $\omega$ at the maximum mass configuration. Here, $\phi_0^{*}$ denotes the central scalar field amplitude at which the mass reaches its maximum, $M_{\rm max}$ is the corresponding maximum mass, and $\omega$ is the scalar field frequency evaluated at that configuration. The mini BS values are $\phi_0^*=0.27106$, $M_{\max}=0.633001$, and $\omega=0.853048$ \cite{Colpi:1986ye}. As $\beta\to0^{-}$, all three quantities converge to these values.

A complementary reference for the weak-field configurations is developed in Appendix~\ref{sec:nr-correspondence}. The Gaussian variational approximation to the Newtonian Schr\"odinger-Poisson system relates the equilibrium size and frequency to the particle number and logarithmic coupling, and splits the contributions of gradient energy, gravity, and self-interaction to changes in the configuration size.

\begin{figure}[H]
\centering
\includegraphics[width=0.6\linewidth]{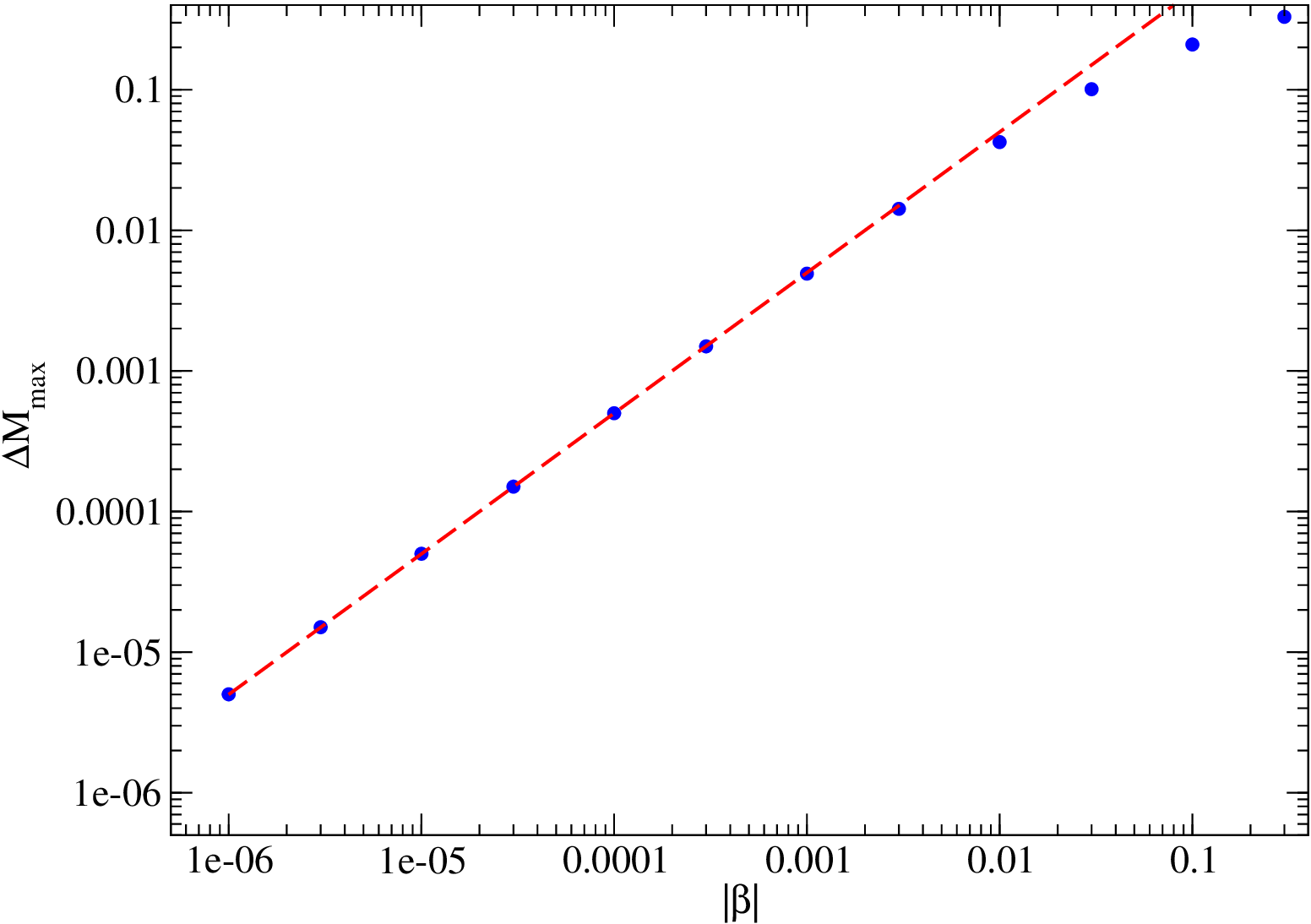}
	\caption{
    The filled circles correspond to the difference between the maximum mass of the mini-boson-star solution and that of the logBS configurations, 
    $\Delta M_{\max}:= M_{\max}^{\mathrm{mini}}-M_{\max}(\beta)$, as a function of $|\beta|$. The dashed red line 
    represents the linear fit $\Delta M_{\max}\simeq 5|\beta|$. While the data deviate from this relation at larger $|\beta|$, 
    they follow the fitted line closely as $|\beta|$ decreases, supporting the linear convergence toward the mini BS limit as $\beta\to0^{-}$.}
	\label{fig:massmaxvsbeta}
\end{figure}

Figure~\ref{fig:massmaxvsbeta} shows the difference between the maximum mass of the mini BS and that of each LogBS configuration, defined as
$
\Delta M_{\rm max}\equiv M_{\max}^{\mathrm{mini}}-M_{\max}(\beta).
$
We plot $\Delta M_{\max}$ as a function of $|\beta|$.  The dashed red line corresponds to the linear fit $\Delta M_{\max}\simeq k\,|\beta|$, where the coefficient ($k=5$) is the slope obtained numerically from the data. 
The results indicate that $\Delta M_{\max}$ vanishes linearly as $\beta\to0^{-}$.
\begin{table}[t]
    \centering
    \caption{Properties of the maximum mass configurations for
    the logarithmic self interaction model as $\beta\to0^{-}$.
    The mini BS values are included for comparison.}
    \label{tab:mini_boson_limit}
    \begin{tabular}{|c|c|c|c|}
        \hline
        \hline
        $|\beta|$ & $\phi_0^*$ & $M_{\max}$ & $\omega$ \\
        \hline
        \hline
         Mini boson star & 0.27106 & 0.633001 & 0.853048 \\
         $10^{-6}$ & 0.27106 & 0.632996 & 0.853049 \\
         $10^{-5}$ & 0.27111 & 0.632951 & 0.853057 \\
         $10^{-4}$ & 0.27156 & 0.632500 & 0.853139 \\
        $10^{-3}$ & 0.27597 & 0.628082 & 0.853981 \\
        \hline
    \end{tabular}
\end{table}
The linear convergence of the maximum mass toward the mini BS limit is not a direct consequence of the form of the logarithmic potential. Although the coupling term vanishes as $\beta\to0^{-}$ at any fixed, nonzero field amplitude, the asymptotic behavior of the scalar field differs qualitatively from the mini BS case.
For mini BS, the radial Klein--Gordon equation reduces asymptotically to $\phi''+(2/r)\phi'\simeq(\mu^2-\omega^2)\phi$, whose decaying solution, for $\omega<\mu$, behaves as $\phi(r)\sim r^{-1}\exp(-\sqrt{\mu^2-\omega^2}\,r)$.
In contrast, the logarithmic case with $\beta<0$, the asymptotic equation takes the form $\phi''+(2/r)\phi'\simeq(\mu^2-\omega^2+|\beta||\ln\phi^2|)\phi$. Since the term $|\ln\phi^2|$ becomes dominant as $\phi\to0$, the effective coefficient increases without bound as the field amplitude decreases leading to a Gaussian asymptotic profile of the form $\phi(r)\sim A\exp(-|\beta|r^2/2)$. 
This faster asymptotic decay results in a more spatially localized distribution. However, its impact on global properties, such as the total mass becomes negligible.

 \subsection{Universal behavior in the strong-coupling limit}
 \label{sec:universal}

\begin{figure}[H]
\centering
\includegraphics[width=0.6\linewidth]{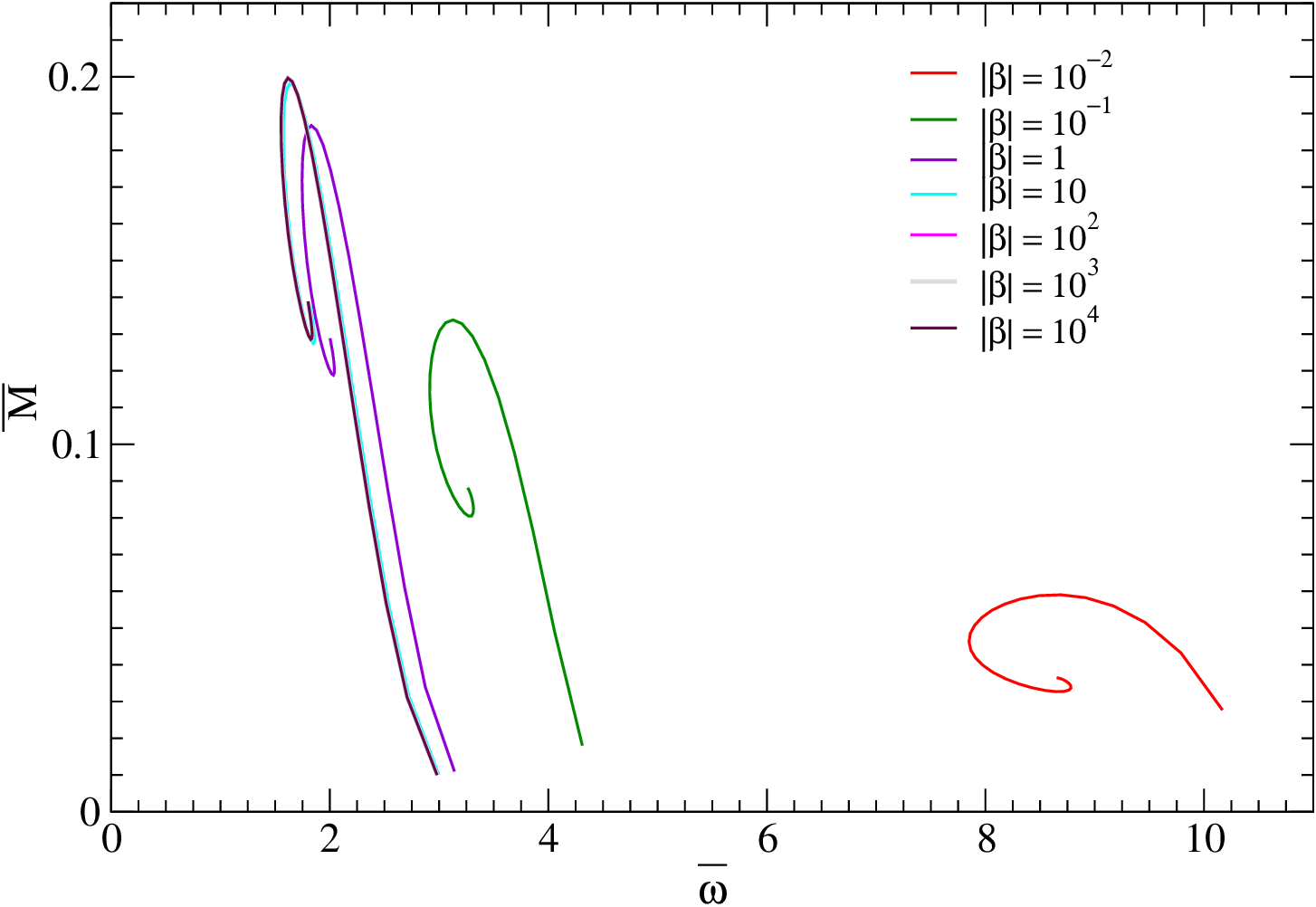}
	\caption{Rescaled mass $\bar{M}=M\sqrt{|\beta|}$ as a function of the rescaled frequency $\bar{\omega}=\omega/\sqrt{|\beta|}$ for some values of the logarithmic coupling. The convergence of the curves illustrates the universal behavior approached in the strong
    coupling limit. The curves with the largest $|\beta|$ are indistinguishable to each other.}
	\label{fig:massvsw_beta}
\end{figure}

We now investigate the strong coupling limit $|\beta|\to\infty$, for which the equilibrium solutions exhibit a universal behavior. In order to identify the relevant scaling, we introduce the dimensionless radial coordinate and frequency,
\begin{equation}
x=r\sqrt{|\beta|},\qquad
\bar{\omega}=\frac{\omega}{\sqrt{|\beta|}}.
\label{eq:scaling-r}
\end{equation}
Using this scaling, we can define the reescaled
mass, particle number, energy density, and pressures as
\begin{equation}
\bar{M}=M\sqrt{|\beta|},\qquad
\bar{N}=N|\beta|,\qquad
\bar{\rho}=\frac{\rho}{|\beta|},\qquad
\bar{p}_{r,t}=\frac{p_{r,t}}{|\beta|}.
\end{equation}
The scalar field $\phi$, the metric functions $a$ and $\alpha$ are left unscaled. 
For $\beta=-|\beta|$, the rescaled field equations become
\begin{equation}
\begin{aligned}
\frac{a_x}{a}
&=\frac{1-a^2}{2x}
+\frac{x}{2}\left[
\phi_x^2+a^2\left(
\frac{\hat{\omega}^2\phi^2}{\alpha^2}
+\hat{U}\right)\right],\ \\
\frac{\alpha_x}{\alpha}
&=\frac{a^2-1}{2x}
+\frac{x}{2}\left[
\phi_x^2+a^2\left(
\frac{\hat{\omega}^2\phi^2}{\alpha^2}
-\hat{U}\right)\right],\\
\phi_{xx}
&=-\left(\frac{2}{x}
+\frac{\alpha_x}{\alpha}
-\frac{a_x}{a}\right)\phi_x
+a^2\left(\hat{U}_\phi
-\frac{\hat{\omega}^2}{\alpha^2}\right)\phi,
\end{aligned}
\label{eq:reescaled-ecs}
\end{equation}
where subscripts $x$ denote derivatives with respect to the rescaled radial coordinate. The rescaled potential and its derivative are
\begin{equation}
\hat{U}:=\frac{U}{|\beta|}
=\phi^2\left(\varepsilon+1-\ln\phi^2\right),
\qquad
\hat{U}_\phi:=\frac{U_\phi}{|\beta|}
=\varepsilon-\ln\phi^2,
\qquad
\varepsilon=\frac{\mu^2}{|\beta|}.
\end{equation}
The strong coupling limit corresponds to $\varepsilon\to0$, so that in this limit the field equations~\eqref{eq:reescaled-ecs}, contain no explicit model parameter. Therefore, at fixed central scalar field amplitude, the rescaled equilibrium configurations approach universal profiles independent of $\beta$. This universality implies that the dimensionless mass and frequency approach limiting values, $M\propto|\beta|^{-1/2}$ and $\omega\propto|\beta|^{1/2}$. Similarly, $N\propto|\beta|^{-1}$. 
Our numerical results confirm this behavior for the maximum mass configurations, yielding $\bar{M}_{\max}\to0.1997$, $\bar \omega\to1.61999$ and $\phi_{0,*}\to0.644$ as $|\beta|\to\infty$.
Figure~\ref{fig:massvsw_beta} shows the rescaled mass $\bar{M}=M\sqrt{|\beta|}$ as a function of the rescaled frequency $\bar{\omega}=\omega/\sqrt{|\beta|}$ for several values of the coupling parameter, ranging from $|\beta|=10^{-2}$ to $10^4$. The curves progressively converge as $|\beta|$ increases and become indistinguishable for the largest values considered. 
When expressed in terms of the rescaled variables, the mass frequency relation approaches a parameter independent curve as $|\beta|\to\infty$. This convergence indicates that the overall structure of the equilibrium sequence approach well defined limiting values.

\subsection{Other properties}
\label{sec:other_properties}

The large values of the scalar field frequency $\omega$ of the configurations  reflect a fundamental difference between
LogBSs and mini BS with only a mass term. In the latter case, the asymptotic KG equation imposes the familiar bound $\omega<\mu$ (see for instance Ref.~\cite{Herdeiro:2017fhv}), whereas this restriction does not apply to the logarithmic model.
To understand this distinction, let us consider again the radial KG equation in the asymptotic region,
\begin{equation}
\phi''\simeq a^2\left(U_\phi-\frac{\omega^2}{\alpha^2}\right)\phi,
\end{equation}
where $U_\phi=dU/d(\phi^2)$. For a free massive scalar field, $U_\phi=\mu^2$, and asymptotic flatness implies $\alpha,a\to1$. Exponential decay therefore requires $\omega^2<\mu^2$, yielding the standard mini BS condition $\omega<\mu$. In contrast, for the logarithmic potential,
\begin{equation}
U_\phi=\mu^2+\beta\ln(\phi^2),
\end{equation}
and $\beta<0$ implies $U_\phi\to+\infty$ as $\phi\to0$. Consequently, the effective coefficient in the radial equation becomes positive and unbounded at large radii, allowing a localized configurations even when $\omega>\mu$. 
Thus, the usual frequency bound for mini BS is not a constraint on the logarithmic model and
the frequency is instead determined by the global solution. This can be illustrated in the flat space limit, where the exact Gaussian solution gives (see Appendix \ref{sec:appendix}):
\begin{equation}
\omega^2\simeq\mu^2+|\beta|
\left(3-\ln\phi_0^2\right).
\label{eq:flat_frequency_discussion}
\end{equation}
For small $\phi_0$, the logarithmic contribution is dominant. For example, setting $\mu=1$, $\beta=-100$, and $\phi_0=0.01$ gives $\omega\simeq34.96$. Similarly, for $\beta=-10^4$ and $\phi_0=0.05$, Eq.~\eqref{eq:flat_frequency_discussion} yields $\omega\simeq296$. These estimates illustrate why frequencies much larger than the scalar mass can occur at strong coupling. 
Such larger values can be also understood in terms of the rescaling introduced above. Writing the potential as
\begin{equation}
U=-|\beta|\phi^2
\left[\ln\left(\frac{\phi^2}{\phi_*^2}\right)-1\right],
\qquad {\rm where}
 \qquad \phi_*^2=\exp\left(\frac{\mu^2}{|\beta|}\right),
\end{equation}
shows that $\mu$ sets a reference scale for the scalar field, while $\sqrt{|\beta|}$ determines the characteristic frequency scale. Accordingly, the dimensionless frequency $\bar\omega=\omega/\sqrt{|\beta|}$ tends to a constant of the order of unity in the strong coupling regime, even as the unscaled frequency becomes large.
Thus, the localization of the scalar configurations considered here
is not governed by the mass threshold of a massive scalar field but by the logarithmic self interaction, for which $U_\phi\to+\infty$ as $\phi\to0$. This behavior produces a Gaussian tail that removes the usual requirement $\omega<\mu$. Consequently, the frequency bound and the associated interpretation of binding in terms of the particle mass $\mu$ do not directly apply to LogBSs.

\section{Conclusions and remarks}
\label{sec:conclusions}

The existence of localized, nodeless configurations requires a negative self-interaction parameter, $\beta<0$. In this case, the derivative of the potential that directly affects the solutions $U_\phi=\mu^2+\beta\ln(\phi^2)$ diverges to positive infinity as $\phi\to0$, favoring a rapidly decaying scalar field tail with Gaussian asymptotics. In contrast, for $\beta>0$, $U_\phi\to-\infty$, and the asymptotic radial equation favors oscillatory behavior rather than monotonic decay. 

The equilibrium families present several distinctive features. Unlike mini BSs, for which the bound state condition requires $\omega<\mu$, the logarithmic self interaction allows frequencies above the mass scale $\mu$. 
Despite this variation, all the equilibrium sequences considered show a qualitatively similar mass central amplitude relation; the mass initially increases with $\phi_0$, reaches a maximum, and subsequently decreases. The corresponding mass frequency curves display the characteristic spiral structure of BSs families. 

Two limiting regimes further characterize the equilibrium families. In the limit $\beta\to0^{-}$, the mini-boson-star solutions are recovered, with numerical results indicating linear convergence in $|\beta|$. In particular, for $|\beta|\lesssim10^{-3}$, the differences in the maximum mass, central scalar field amplitude at the maximum mass configuration, and corresponding frequency scale approximately as $M_{\max}^{\mathrm{mini}}-M_{\max}(\beta)\simeq5.015|\beta|$, $\phi_0^*-\phi^{*}_{0,\mathrm{mini}}\simeq5.05|\beta|$, and 
$\omega -\omega_{\mathrm{mini}}\simeq0.90|\beta|$.
In the limit $|\beta|\to\infty$, the equilibrium sequences approach a universal mass frequency relation when expressed in terms of the rescaled variables defined in Sec.~\ref{sec:universal}. In particular, the maximum mass follows the asymptotic scaling $M_{\max}\simeq0.19968/\sqrt{|\beta|}$. For $\beta=-10^4$, this gives $M_{\max}\simeq0.0020$, illustrating that the configurations become less massive as the magnitude of the self interaction grows. Finally, although the solutions converge toward the mini BS family in the weak coupling limit, their asymptotic scalar field profiles remain qualitatively distinct for every $\beta<0$. The logarithmic term produces a Gaussian tail, however, the departure from the mini BS tail becomes appreciable only in the far-field region
and has a negligible effect on the global quantities $M$ and $\omega$ at the numerical accuracy considered here.

The strong coupling limit, also reveals a universal structure in the equilibrium sequences. 
This behavior follows from the logarithmic form of the self interaction, a rescaling of the scalar field shifts the logarithm by an additive constant, which can be absorbed into the mass parameter.  
By defining $\phi=e^{\varepsilon/2}\psi$, the system with nonzero $\mu$ can be mapped to the corresponding $\mu=0$ system with a different effective gravitational coupling.
For finite $\mu$, deviations from universality are controlled by corrections of order $\mu^2/|\beta|$. 
The universal sequence can be obtained by solving the system with $\mu=0$ and $\beta=-1$. The resulting values agree with the strong coupling limit. At the maximum mass configuration, we obtain $\phi_0^*=0.64385$, $\bar{M}_{\max}=0.19968$, 
$\bar{\omega}=1.62$.

The Gaussian solution of the logarithmic KG equation in flat spacetime determines the pressure anisotropy induced by the interaction, while the Newtonian Schrödinger–Poisson variational approximation provides weak gravity mass-frequency and size-response references. Both share a gravity free localization scale set by the balance between gradient energy and logarithmic confinement.

These results provide a basis for further investigations of the physical properties and stability of LogBSs. In particular, a systematic analysis of radial perturbations would be needed to establish the stability of the equilibrium configurations and to determine how the logarithmic coupling modifies the stability boundaries relative to mini BS and their relatives. These questions will be addressed in future work.


\section{Acknowledgments}

This work was partially supported by 
DGAPA-UNAM through grant IN107026
and by the programme HORIZON-MSCA2021-SE-01 Grant No. NewFun-FiCO101086251.
J.M. acknowledges support from the Investigadores e
Investigadoras por México (IIxM) program of the Secretaría
de Ciencia, Humanidades, Tecnología e Innovación (SECIHTI).
\newpage

\appendix

\section{Newtonian limit and Gaussian reference configurations}
\label{sec:nr-correspondence}

\begin{figure}[t]
    \centering
    \includegraphics[width=0.8\linewidth]{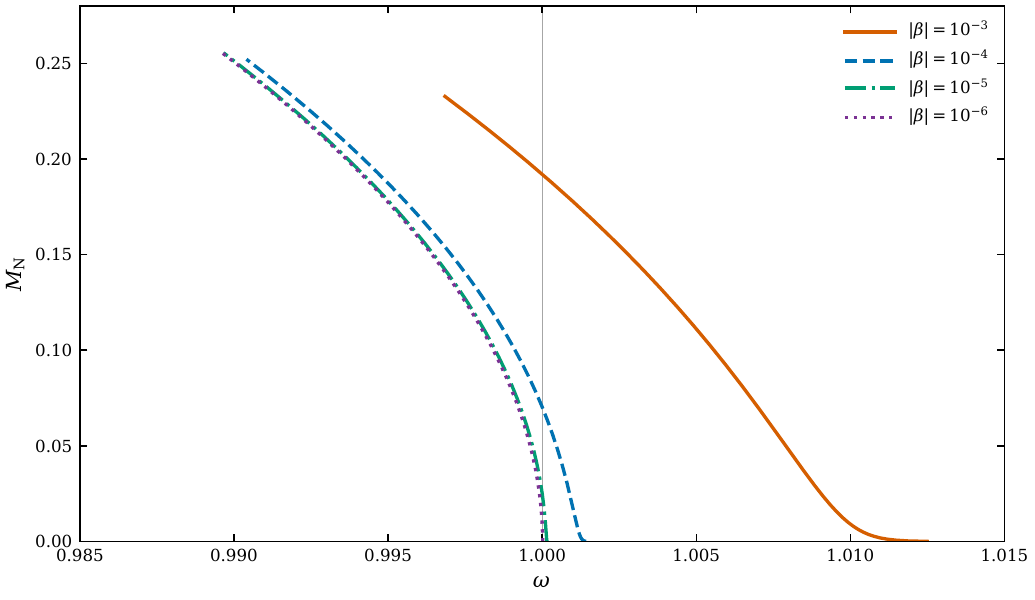}
    \caption{Mass--frequency sequences obtained using the Gaussian variational approximation to the Newtonian Schr\"odinger--Poisson system, Eqs.~\eqref{eq:nr-gaussian-equilibrium} and~\eqref{eq:nr-gaussian-frequency}. The calculation uses $\mu=1$, $\Psi_*^2=1$, and $10^{-4}\leq N_{\mathrm N}\leq0.3$, with $M_{\mathrm N}=\mu N_{\mathrm N}$ and $\omega=\mu+\epsilon$. The curves correspond to negative relativistic couplings with magnitudes $|\beta|=10^{-3},\ldots,10^{-6}$. Only configurations for which all five ratios in Eq.~\eqref{eq:nr-validity-diagnostics} are below $0.02$ are shown.}
    \label{fig:nr-mass-frequency-reference}
\end{figure}

The Newtonian limit provides a useful complementary description of the relativistic configurations in terms of the Schroedinger--Poisson system. This formulation provides a simple variational picture of the competition between different energy components associated with the scalar field configurations and may help identify the physical origin of some features observed in the fully relativistic solutions.

\subsection{Field equations and normalization}
The Schr\"odinger--Poisson~(SP) approach assumes that, the relativistic scalar field is described in terms of a slowly varying complex wavefunction $\Psi_{\mathrm N}$, obtained after factoring out the rapid oscillation associated with the particle rest mass of the field $\Psi(t,\mathbf r)$. 
\begin{equation}
    \Psi(t,\mathbf r) =\frac{e^{-i\mu t}}{\sqrt{2\mu}}\, \Psi_{\mathrm N}(t,\mathbf r),
    \label{eq:nr-envelope}
\end{equation}
Its squared modulus represents the particle number density\footnote{
Note that the wavefunction $\Psi_{\mathrm N}$ differs in meaning of the the dimensionless scalar field introduced in Eq.~\eqref{eq:action}. In units $c=\hbar=1$, $\Psi_{\mathrm N}$ has dimensions of $L^{-3/2}$, so that $|\Psi_{\mathrm N}|^2$ represents a particle-number density.
}, while its normalization determines the Newtonian particle number
\begin{equation}
    N_{\mathrm N} =\int|\Psi_{\mathrm N}|^2\,d^3r.
    \label{eq:newtonian-number}
\end{equation}
%
%
%
To retain the field normalization explicitly, we write the logarithm in the scalar potential as $\ln(|\Psi|^2/\Psi_*^2)$, with fixed reference amplitude $\Psi_*$. The Newtonian potential $\Phi_{\mathrm N}$ is related to the lapse function in Eq.~\eqref{eq:metric} as $\alpha^2\simeq1+2\Phi_{\mathrm N}$. Applying the Newtonian reduction of the scalar-field equations~\cite{Chavanis:2016shp} gives SP system~\cite{Chavanis:2016ial}
\begin{align}
    i\partial_t\Psi_{\mathrm N} &= \left[ -\frac{\nabla^2}{2\mu} +\mu\Phi_{\mathrm N} -\beta_{\mathrm N} \ln\left(\frac{|\Psi_{\mathrm N}|^2}{n_*}\right) \right]\Psi_{\mathrm N},
    \label{eq:nr-log-schrodinger}\\
    \nabla^2\Phi_{\mathrm N} &=4\pi\mu|\Psi_{\mathrm N}|^2,
    \label{eq:nr-poisson}
\end{align}
with $\Phi_{\mathrm N}\to0$ at spatial infinity and
\begin{equation}
    \beta_{\mathrm N}=-\frac{\beta}{2\mu}, \qquad n_*=2\mu\Psi_*^2.
    \label{eq:nr-dictionary}
\end{equation}
Thus, the negative relativistic coupling corresponds to $\beta_{\mathrm N}>0$ in the Newtonian \st{equation} approach. The resulting logarithmic interaction supports localized configurations by balancing gradient kinetic energy, as shown below.

The Newtonian approximation assumes a weak gravitational field ($|\Phi_{\mathrm N}|\ll1$), gradients ($|\nabla\Psi_{\mathrm N}|/\mu|\Psi_{\mathrm N}|\ll1$), and small frequency shifts and self interaction energies compared with $\mu$. The diagnostics used to assess these conditions for the Gaussian configurations are given below.

\subsection{Gaussian equilibria and frequency}
To estimate the energy balance in the Newtonian regime, we adopt a spherically symmetric Gaussian ansatz for the particle number density,
\begin{equation}
n(r):=|\Psi_{\mathrm N}|^2 =
\frac{N_{\mathrm N}}{\pi^{3/2}R^3}e^{-r^2/R^2},
\label{eq:nr-gaussian-density}
\end{equation}
where $R$  characterizes the spatial extent of the configuration. For stationary configurations, we write $\Psi_{\mathrm N}(t,\mathbf r)=\Psi_{\mathrm N,0}(\mathbf r)e^{-i\epsilon t}$, where $\epsilon=\omega-\mu$ is the frequency measured relative to the rest mass energy.
The SP system \eqref{eq:nr-log-schrodinger} in the Newtonian regime can be written in the variational form
 $i\partial_t\Psi_{\mathrm N}
    =\frac{\delta U_{\mathrm N}}{\delta\Psi_{\mathrm N}^*}
$,
where the energy functional
$U_{\mathrm N}$, represents the energy associated with the spatial dynamics of the field
and is given explicitly by
\begin{align}
    U_{\mathrm N}={}& \int d^3x\,\frac{|\nabla\Psi_{\mathrm N}|^2}{2\mu} +\frac12\int d^3x\,\mu n\Phi_{\mathrm N} -\beta_{\mathrm N}\int d^3x\, n\left[\ln\left(\frac{n}{n_*}\right)-1\right].
\label{eq}
\end{align}
The first term is the (gradient) kinetic energy arising from spatial variations of the wavefunction. It is positive and opposes localization, providing the dispersive support characteristic of a wave description. The second term is the gravitational self energy of the configuration. It is negative for an isolated self gravitating system and favors contraction, the factor $1/2$ prevents double counting the gravitational interaction between pairs of mass elements. The last term accounts for the local self interaction of the scalar field, whose contribution to the energetic balance depends on the sign of $\beta_{\mathrm N}$.

Evaluating the Newtonian energy functional $U_{\mathrm N}$ on the Gaussian profile~\eqref{eq:nr-gaussian-density}, after integration in the whole space, gives~\cite{Mastache:2024pfn},
\begin{align}
    U_{\mathrm N}(R) =\frac{3N_{\mathrm N}}{4\mu R^2} -\frac{\mu^2N_{\mathrm N}^2}{\sqrt{2\pi}R} -\beta_{\mathrm N}N_{\mathrm N} \left[ \ln\left( \frac{N_{\mathrm N}}{\pi^{3/2}R^3n_*} \right)-\frac52 \right].
    \label{eq:nr-gaussian-energy}
\end{align}
This is the energy relative to the rest energy, evaluated on the Gaussian ansatz. 
At fixed $N_{\mathrm N}$ and couplings, stationarity with respect to $R$ at $R_0$, $(\partial U_{\mathrm N} /dR)|_{R_0}=0$, yields
\begin{equation}
    \beta_{\mathrm N}R_0^2 +\frac{\mu^2N_{\mathrm N}}{3\sqrt{2\pi}}R_0 -\frac{1}{2\mu}=0.
    \label{eq:nr-gaussian-equilibrium}
\end{equation}
For $\beta_{\mathrm N}>0$, the left-hand side increases monotonically for $R_0>0$, giving a unique positive equilibrium width at a minimum of $U_{\mathrm N}(R)$.
The stationary frequency $\epsilon$, acts as the Lagrange multiplier enforcing fixed particle number and is determined by the constrained variational condition $\delta(U_{\mathrm N}-\epsilon N_{\mathrm N})=0$. Along the equilibrium sequence, it therefore satisfies
\begin{equation}
\epsilon=\frac{d}{dN_{\mathrm N}}U_{\mathrm N}\bigl(R_0(N_{\mathrm N}),N_{\mathrm N}\bigr).
\end{equation}
By the chain rule, the contribution proportional to $dR_0/dN_{\mathrm N}$ vanishes due to the equilibrium condition $(\partial U_{\mathrm N}/\partial R)|_{R_0}=0$, yielding
\begin{align}
    \epsilon =\frac{3}{4\mu R_0^2} -\frac{2\mu^2N_{\mathrm N}}{\sqrt{2\pi}R_0} -\beta_{\mathrm N}
    \left[ \ln\left( \frac{N_{\mathrm N}}{\pi^{3/2}R_0^3n_*} \right)-\frac32 \right].
    \label{eq:nr-gaussian-frequency}
\end{align}
For the Gaussian profile, the radius enclosing $99\%$ of the particle number is $R_{99}=\kappa_{99}R$, with $\kappa_{99}\simeq2.381687$ \cite{Chavanis:2011zi}. Writing the central density as $n_0=N_{\mathrm N}/(\pi^{3/2}R^3)$, to select configurations within the Newtonian regime, we evaluate the following dimensionless ratios
\begin{equation}
\begin{gathered}
    \frac{2\mu N_{\mathrm N}}{\sqrt{\pi}R}, \qquad \frac{3}{4\mu^2R^2}, \qquad \frac{|\beta_{\mathrm N}|\kappa_{99}^2}{\mu}, \qquad
    \frac{|\beta_{\mathrm N}\ln(n_0/n_*)|}{\mu}, \qquad \frac{|\epsilon|}{\mu}.
\end{gathered}
\label{eq:nr-validity-diagnostics}
\end{equation}
These measure, respectively, the central gravitational potential, mean gradient energy per particle relative to $\mu$, logarithmic variation across $R_{99}$, central logarithmic shift, and frequency detuning. Each is required to be below $0.02$ for the equilibrium sequences shown here.
Figure~\ref{fig:nr-mass-frequency-reference} displays the resulting curves using $\omega=\mu+\epsilon$ and the leading-order mass $M_{\mathrm N}=\mu N_{\mathrm N}$. The inset resolves the Newtonian frequency window; the curve endpoints are determined by the adopted validity threshold.

\subsection{Collective size response}
The energy~\eqref{eq:nr-gaussian-energy} also determines the response to a change in the overall configuration size at fixed $N_{\mathrm N}$ and couplings. Assigning the volume $V=4\pi R_{99}^3/3$, we define the collective pressure by virtual work, $\delta U_{\mathrm N}=-P_{\rm coll}\,\delta V$, as in the variational description of logarithmic condensates~\cite{Mastache:2024pfn}. Here, the collective term refers to variation of the single size coordinate $R$. Using $dV/dR=4\pi\kappa_{99}^3R^2$,
\begin{align}
    P_{\rm coll}(R) &=-\frac{1}{4\pi\kappa_{99}^3R^2} \left(\frac{\partial U_{\mathrm N}}{\partial R} \right)_{N_{\mathrm N}} \nonumber\\
    &=\frac{3N_{\mathrm N}} {8\pi\kappa_{99}^3\mu R^5} -\frac{\mu^2N_{\mathrm N}^2} {4\pi\kappa_{99}^3\sqrt{2\pi}R^4} \quad-\frac{3\beta_{\mathrm N}N_{\mathrm N}} {4\pi\kappa_{99}^3R^3}.
    \label{eq:nr-collective-pressure}
\end{align}
The terms describe gradient support, gravitational confinement, and logarithmic confinement. For $\beta_{\mathrm N}>0$, the energy decreases toward its minimum for $R<R_0$ and increases for $R>R_0$. Hence $P_{\rm coll}$ is positive under compression, vanishes at $R_0$, and is negative under expansion.

\begin{figure}[t]
    \centering
    \includegraphics[width=0.5\linewidth]{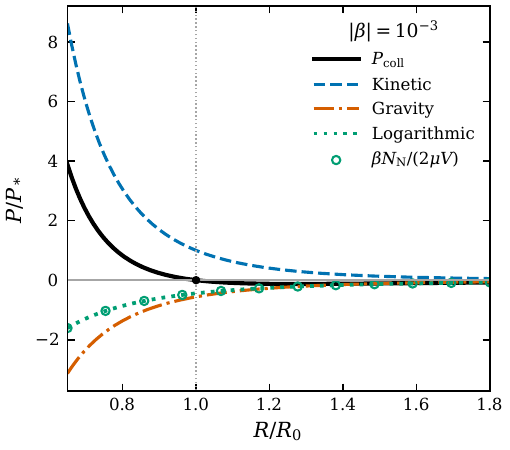}
    \caption{Collective pressure and its kinetic, gravitational, and logarithmic contributions, Eq.~\eqref{eq:nr-collective-pressure}, under size variations at fixed $N_{\mathrm N}=0.1$, with $\mu=G=1$ and $\beta=-10^{-3}$. The width is normalized by its equilibrium value $R_0$, and the pressure by $P_*=3N_{\mathrm N}/(8\pi\kappa_{99}^3\mu R_0^5)$. The collective pressure vanishes at $R/R_0=1$, black dot. Open circles evaluate Eq.~\eqref{eq:log-collective-correspondence} and coincide with the logarithmic contribution. The four spatial ratios in Eq.~\eqref{eq:nr-validity-diagnostics} remain below $0.02$ throughout the displayed interval.}
    \label{fig:nr-collective-pressure}
\end{figure}

For a local interaction energy density $e(n)$, the thermodynamic pressure at fixed particle number is given by $p=n\,de/dn-e$. Applying this relation to the logarithmic contribution in Eq.~\eqref{eq} yields $p_{\log}=-\beta_{\mathrm N}n$. In the case of the scalar field, the self interaction is contained in the potential $U(|\Psi|^2)$ and for the logarithmic form, the corresponding algebraic combination satisfies
\begin{equation}
    |\Psi|^2\frac{dU}{ds}-U=\beta |\Psi|^2.
\label{eq:rel-log-pressure-identity}
\end{equation}
Which, by using Eqs.~\eqref{eq:nr-envelope} and~\eqref{eq:nr-dictionary} in the integral over the configuration, normalized by $V$, it becomes
\begin{equation}
    \frac{1}{V}\int_{\mathbb R^3}\beta |\Psi|^2\,d^3r =\frac{\beta N_{\mathrm N}}{2\mu V} =-\frac{3\beta_{\mathrm N}N_{\mathrm N}} {4\pi\kappa_{99}^3R^3},
    \label{eq:log-collective-correspondence}
\end{equation}
reproducing the logarithmic term in Eq.~\eqref{eq:nr-collective-pressure}. 
Figure~\ref{fig:nr-collective-pressure} show different energy contributions along fixed-particle-number size variations. The collective pressure measures the response of the entire configuration to a change in $R$, whereas the stresses in Eq.~\eqref{eq:press-def} describe its local response at position $r$. Thus, collective equilibrium $P_{\rm coll}(R_0)=0$ coexists with nonzero internal radial and tangential stresses.

\section{Flat space limit and local stresses}
\label{sec:appendix}

In the absence of gravity, the radial Klein--Gordon equation \eqref{eq:kg-phi} reduces to
\begin{equation}
\phi''+\frac{2}{r}\phi'
=\left(\mu^2+\beta\ln(\phi^2)-\omega^2\right)\phi.
\label{eq:kg-flat}
\end{equation}
Let us consider the Gaussian ansatz with amplitude $A$ and width $b$,
\begin{equation}
\phi(r)=A\exp\left(-\frac{r^2}{b^2}\right).
\end{equation}
Direct substitution into equation~\eqref{eq:kg-flat} gives
\begin{equation}
\frac{4r^2}{b^4}-\frac{6}{b^2}
=\mu^2+\beta\ln A^2
-\frac{2\beta r^2}{b^2}-\omega^2.
\end{equation}
The matching of the coefficients of $r^2$ yields the following
\begin{equation}
b^2=-\frac{2}{\beta},
\end{equation}
which requires $\beta<0$ for a real localized Gaussian profile. The constant terms then determine the frequency as
\begin{equation}
\omega^2=\mu^2+|\beta|\left(3-\ln A^2\right).
\label{eq:flat-frequency}
\end{equation}
An important consequence is that the width $b=\sqrt{2/|\beta|}$, is independent of the central amplitude. These relations provide an analytical benchmark for the numerical implementation. In particular, for $\mu=1$, $\phi_0=10^{-3}$, and $\beta=-0.1$, Eq.~\eqref{eq:flat-frequency} gives $\omega\simeq1.637544$, in excellent agreement with the numerical result $\omega\simeq1.637533$.

For the configurations we are interested in, the spacetime is asymptotically flat and the leading order behavior of the scalar field at large radii can be understood from the corresponding flat space equation. For $\beta<0$, the term $U_\phi$ diverges to positive infinity as $\phi\to0$, favoring a rapidly decaying tail consistent with the Gaussian asymptotic profile of the exact flat space solution. For $\beta>0$, $U_\phi\to-\infty$ the asymptotic radial equation has the sign associated with oscillatory behavior rather than monotonic decay. This analysis suggests that localized configurations are favored for negative $\beta$, whereas positive $\beta$ poses an obstacle to obtaining a monotonically decaying scalar field profile.
This behavior is incompatible with the expected nodeless localized profile and is consistent with our numerical shooting tests, which did not yield localized solutions for $\beta=+0.1$. This asymptotic argument supports the restriction to negative $\beta$ configurations considered here, although it does not, by itself, constitute a general nonexistence proof for every possible solution.

\subsection{Local stresses and Gaussian localization}
Substituting the exact Gaussian solution, $\phi(r)=\phi_0 e^{-x^2/2}$, with $x=r\sqrt{|\beta|}$, into Eq.~\eqref{eq:press-def}, and using Eq.~\eqref{eq:flat-frequency}, we obtain $\phi'^2=|\beta|x^2\phi^2$ and $\omega^2-U/\phi^2=|\beta|(2-x^2)$. Setting $\alpha=a=1$, the terms proportional to $x^2$ combine with opposite signs in the radial and tangential pressures, yielding
\begin{equation}
\frac{p_r}{p_r(0)}=e^{-x^2}, \qquad
\frac{p_t}{p_r(0)}=(1-x^2)e^{-x^2},
\label{eq:press}
\end{equation}
where $p_r(0)=|\beta|\phi_0^2$.

The tangential pressure changes sign at $x=1$ and reaches its minimum, $p_t/p_r(0)=-e^{-2}$, at $x=\sqrt{2}$. Thus, the localized logarithmic field already supports a negative tangential-pressure region in flat spacetime.

\begin{figure*}[t]
    \centering
    \includegraphics[width=\textwidth]{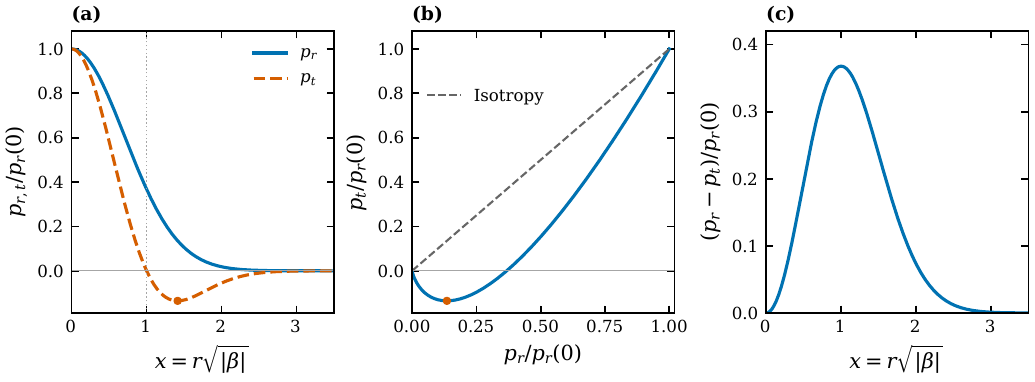}
    \caption{Local stresses of the exact Gaussian solution of the logarithmic Klein--Gordon equation in Minkowski spacetime. (a) Normalized radial and tangential pressures, Eq.~\eqref{eq:press}. The radial pressure remains positive, while the tangential pressure changes sign at $x=1$ and reaches its minimum at $x=\sqrt{2}$, indicated by the marker. (b) Normalized tangential versus radial pressure; the dashed diagonal denotes isotropy, and the marker identifies the tangential-pressure minimum. (c) Normalized stress difference, $(p_r-p_t)/p_r(0)=x^2e^{-x^2}$. Panels (b) and (c) follow Eq.~\eqref{eq:flat-pressure-anisotropy}, with $x=r\sqrt{|\beta|}$.}
    \label{fig:flat-anisotropy-reference}
\end{figure*}

Eliminating $x$ gives the pressure relation and anisotropy
\begin{align}
 \label{eq:flat-pressure-anisotropy}
    \frac{p_t}{p_r(0)} &= \frac{p_r}{p_r(0)} \left[ 1+\ln\left(\frac{p_r}{p_r(0)}\right) \right], \nonumber\\
    \frac{p_r-p_t}{p_r(0)} &=x^2e^{-x^2}.   
\end{align}
Figures in~\ref{fig:flat-anisotropy-reference} illustrate these exact relations.

The localization scale also matches the gravity-free Newtonian Gaussian. Omitting the gravitational term from Eq.~\eqref{eq:nr-gaussian-energy}, stationarity balances the gradient contribution, proportional to $R^{-2}$, against the logarithmic contribution, proportional to $\ln R$, and yields
\begin{equation}
    R^2=\frac{1}{2\mu\beta_{\mathrm N}} =\frac{1}{|\beta|} =\frac{b^2}{2}.
    \label{eq:gaussian-width-correspondence}
\end{equation}
The relation $R=b/\sqrt{2}$ follows because $b$ parametrizes the field amplitude, while $R$ parametrizes its squared modulus in Eq.~\eqref{eq:nr-gaussian-density}.

\bibliography{refs}
\bibliographystyle{ieeetr}

\end{document}